%% file: eprint.tex
\documentclass[10pt, paper=a4, UKenglish]{article}
\usepackage{graphicx}
\def\Title#1{\begin{center} {\Large #1 } \end{center}}
\def\Author#1{\begin{center}{ \sc #1} \end{center}}
\def\Address#1{\begin{center}{ \it #1} \end{center}}

\newcommand\pubblock{\rightline{\begin{tabular}{l} Proceedings of the CTD 2025\\ \pubnumber\\
         \pubdate  \end{tabular}}}

\newenvironment{Abstract}{\begin{quotation} \begin{center} 
             \large ABSTRACT \end{center}\bigskip 
      \begin{center}\begin{large}}{\end{large}\end{center} \end{quotation}}

\newenvironment{Presented}{\begin{quotation} \begin{center} 
             PRESENTED AT\end{center}\bigskip 
      \begin{center}\begin{large}}{\end{large}\end{center} \end{quotation}}

\def\Acknowledgements{\bigskip  \bigskip \begin{center} \begin{large}
      \bf ACKNOWLEDGEMENTS \end{large}\end{center}}

\input econfmacros.tex

\usepackage{color}
\usepackage{lineno}
\usepackage{subfig}
\usepackage{hyperref}
\usepackage{siunitx}
\usepackage[capitalise]{cleveref}
\usepackage{doi}
\usepackage{biblatex} 
\usepackage[export]{adjustbox}
\newcommand\pubnumber{PROC-CTD2025-100}

\newcommand\pubdate{\today}

\def\affiliation{
on behalf of the PANDA collaboration\\
$^1$Institute of Nuclear Physics, University of Münster, Germany\\
$^2$Department of Physics and Astronomy, Uppsala University, Sweden}

\newcommand{\conference}{Connecting the Dots Workshop (CTD 2025)\\
November 10-14, 2025}

\usepackage{fancyhdr}
\definecolor{mygrey}{RGB}{105,105,105}
\begin{document}


\large
\begin{titlepage}
\pubblock

\vfill
\Title{Advances in Low-Energy Particle Track Reconstruction with Interaction Graph Neural Networks at the PANDA Experiment}
\vfill

\Author{Nikolai in der Wiesche$^1$, Adeel Akram$^2$}
\Address{\affiliation}
\vfill

\begin{Abstract}
  The performance of a track reconstruction algorithm utilizing an interaction neural network (IGNN) was studied using the simulated detector response of the future PANDA experiment for $p\bar{p}\to\Xi^-\bar{\Xi}^+$ events. It was demonstrated that the IGNN generalizes well, reaching an algorithm tracking efficiency of over 94\% for the hyperon events, after training the IGNN with isotropically distributed muon tracks. By continuing the training with hyperon events, an efficiency of over 96\% could be achieved, while also lowering the clone and ghost rates. Furthermore, particles with a transverse momentum below \qty{50}{MeV\per c} were successfully reconstructed, with only a small reduction in the algorithm efficiency below \qty{150}{MeV\per c}. Due to their long lifetimes hyperons have mean travel distances of several centimeters within the detector setup. It was observed that the radial distance of the track origin from the primary interaction point only leads to reduced efficiency if the origin was within the detector volume. These results further demonstrate the merits of implementing the IGNN-based track reconstruction algorithm for hyperon reconstruction with the PANDA experiment, and similar low- to intermediate-energy hadron experiments in the future.  
\end{Abstract}

\vfill

\begin{Presented}
\conference
\end{Presented}
\vfill
\end{titlepage}
\def\thefootnote{\fnsymbol{footnote}}
\setcounter{footnote}{0}
%

\normalsize 


\section{Introduction}
\label{intro}
One of the most fundamental questions in modern physics concerns the reason for the observed matter-antimatter asymmetry in our universe. One of the necessary criteria to explain this asymmetry is the existence of processes that simultaneously violate parity and charge conjugation. A promising probe for potentially CP-violating processes are the production and decay processes of hyperon-anti-hyperon pairs \cite{Schonning.2020}. Such pairs can be efficiently produced in proton-anti-proton annihilation facilitated by the future PANDA (anti-Proton ANnihilation at DArmstadt) experiment \cite{Collaboration.23032009}.\\
Reconstructing the ground state hyperons $\Lambda$ and $\Xi$ via the signals left by their daughter particles has proven to be challenging. Due to their dominant decay via the weak interaction, these hyperons have comparably long lifetimes, leading to mean flight distances of $\tau c=\qty{7.89}{\cm}$ and $\tau c =\qty{4.91}{\cm}$ for the $\Lambda$ and $\Xi$ baryons, respectively \cite{Navas.2024}. Additionally, the pions and (anti-)protons produced by the hyperons, at typical PANDA energies, have low transverse momenta, which, in the magnetic field of the solenoid, leads to highly curved trajectories. Further complications arise due to the energy loss of particles within the detector material, which causes deviations from the ideal helix trajectory. Classical track-finding algorithms, typically assuming that all tracks originate from the interaction point (IP), only achieve track reconstruction efficiencies of 45\% for tracks originating from hyperon decays \cite{Alicke.2023}. Even more specialized classical algorithms implemented for the PANDA experiment only reach up to 79\% tracking efficiency \cite{Alicke.2023}. They are primarily constrained by the need to distinguish and separately treat primary and secondary tracks, which leads to efficiency losses and high clone rates when false identifications are made. An alternative to these classical algorithms are machine-learning-based techniques, which are seeing growing adoption in the high-energy physics community \cite{Amrouche.2020,Amrouche.2023}. In particular, the implementation of graph neural networks appears to offer great promise for track reconstruction in non-Euclidean detector geometries, such as the inner tracker of the PANDA experiment.\\
In this work, the performance of the interaction graph neural network (IGNN) based track reconstruction pipeline presented in Ref. \cite{Akram.2025} is further studied using simulated $p\bar{p}\to\Xi^-\bar{\Xi}^+$ events.

\section{The PANDA Experiment}
\label{experiment}
\begin{figure}[!htb]
  \centering
  \subfloat[]{\includegraphics[width=0.6\linewidth]{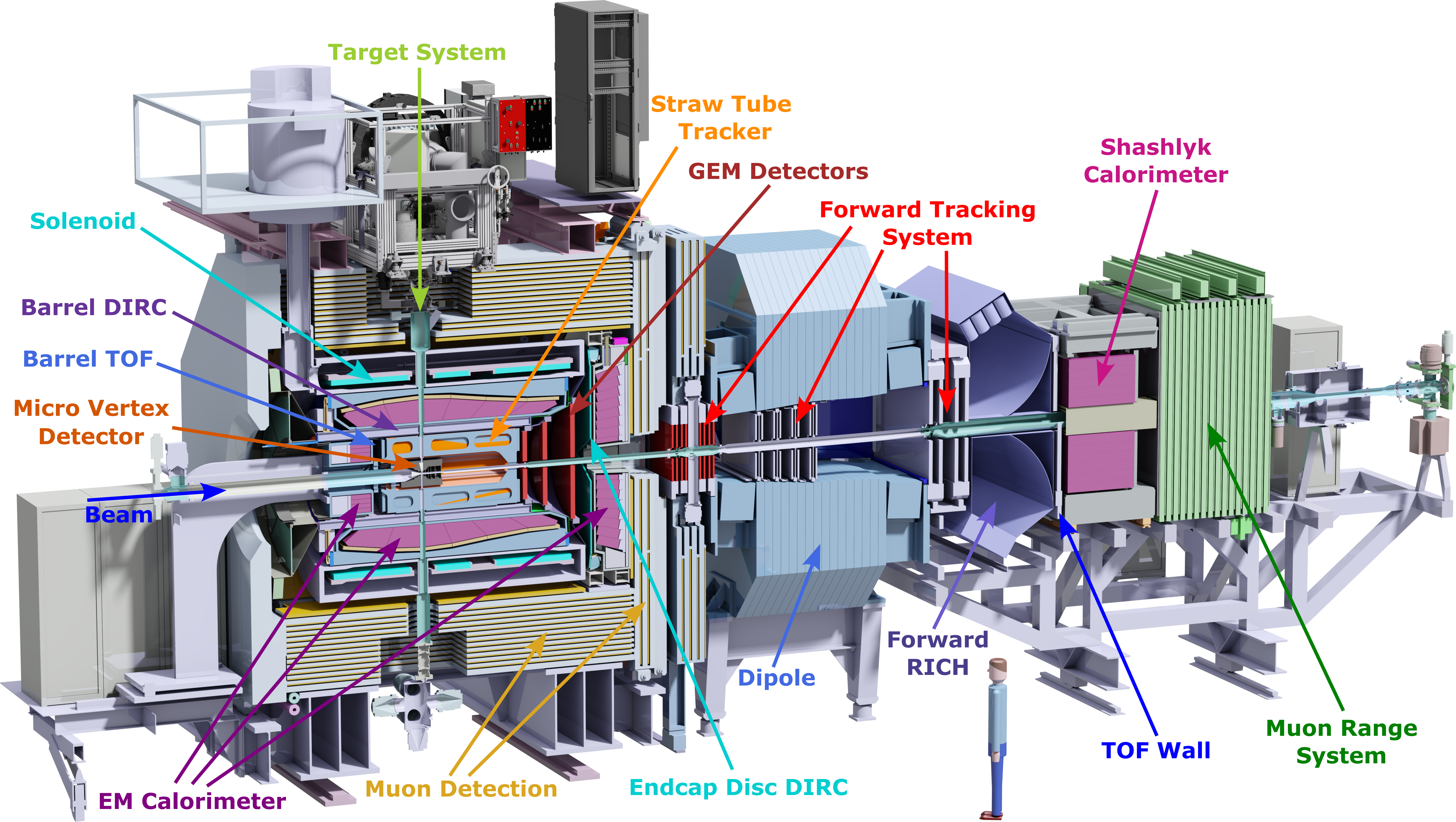}}
  \qquad
  \subfloat[]{\includegraphics[width=0.3\linewidth]{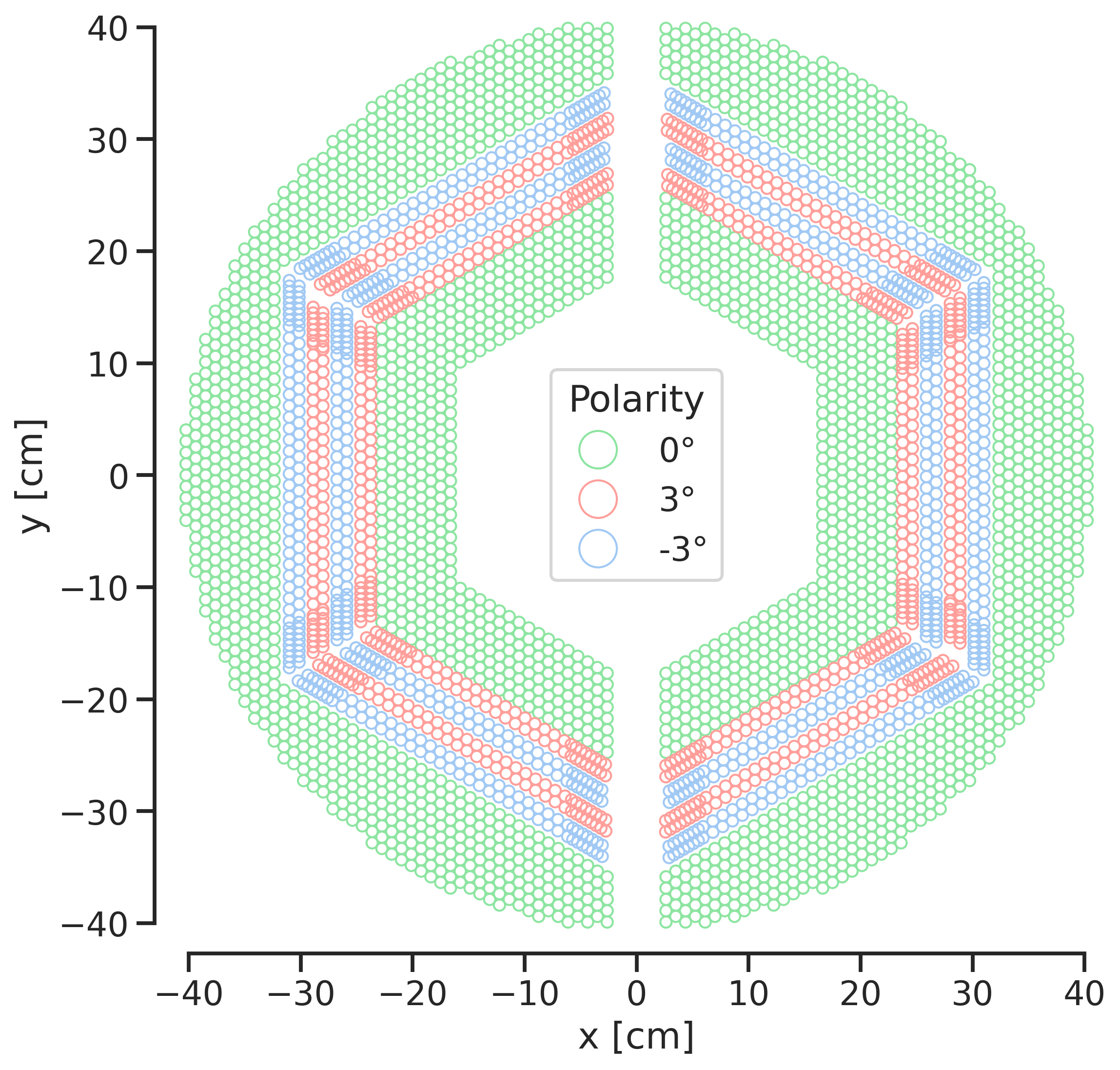}}
  \caption{A schematic depiction of the full PANDA experimental setup (a) and a $xy$-projection of the straw tube arrangement of the STT (b). The  straw tubes are colored according to their angle with respect to the beam line, which represents the $z$-axis.}
  \label{fig:PANDA_STT}
\end{figure}

The PANDA experiment, depicted in \cref{fig:PANDA_STT} (a), will be located at the Facility for Anti-proton and Ion Research (FAIR) in Darmstadt, and will measure collisions of an anti-proton beam with a hydrogen or deuterium cluster target, or a foil, with a predicted interaction rate of \qtyrange{1}{20}{MHz} \cite{Gutbrod.,Gutbrod.b}. A detailed description of the PANDA experiment can be found in refs. \cite{Collaboration.23032009,Barucca.2021}.\\
For the track reconstruction presented in this work, exclusively information from the straw tube tracker (STT) is used. The STT consists of 4224 single-channel straw tubes arranged in a hexagonal pattern in up to 27 layers around the IP, within the \qty{2}{T} magnetic field of the solenoid. A $xy$-projection of the STT tubes can be seen in \cref{fig:PANDA_STT} (b). Charged particles traversing a tube induce an electronic signal, which will in the following be referred to as a \textit{hit}. Additionally, the isochrone radius, which is the radial distance of closest approach between the particle trajectory and the tube center, can be determined from the electronic signal. To measure the $xy$-position of a hit, 15-19 tube layers are aligned parallel to the beam direction, while 8 tube layers are skewed by $\pm\ang{2.9}$ with respect to the beam axis in order to reconstruct the $z$-position of a hit \cite{IkegamiAndersson.2021}. With this geometry, the STT covers polar angles between $\ang{22}$ and $\ang{140}$.\\
To process the data collected by the PANDA experiment and perform simulations, the PandaRoot software framework is used \cite{Spataro.2011}.   In this study, PandaRoot was used to produce Monte Carlo (MC) events and simulate the propagation of the generated particles and their daughter particles through the PANDA setup, thereby creating hits in the STT. More information about the generated simulation samples will be given in the next section.

\section{Simulation}
\label{data_gen}
\begin{figure}[!htb]
  \centering
  \subfloat[]{\includegraphics[width=0.4\linewidth]{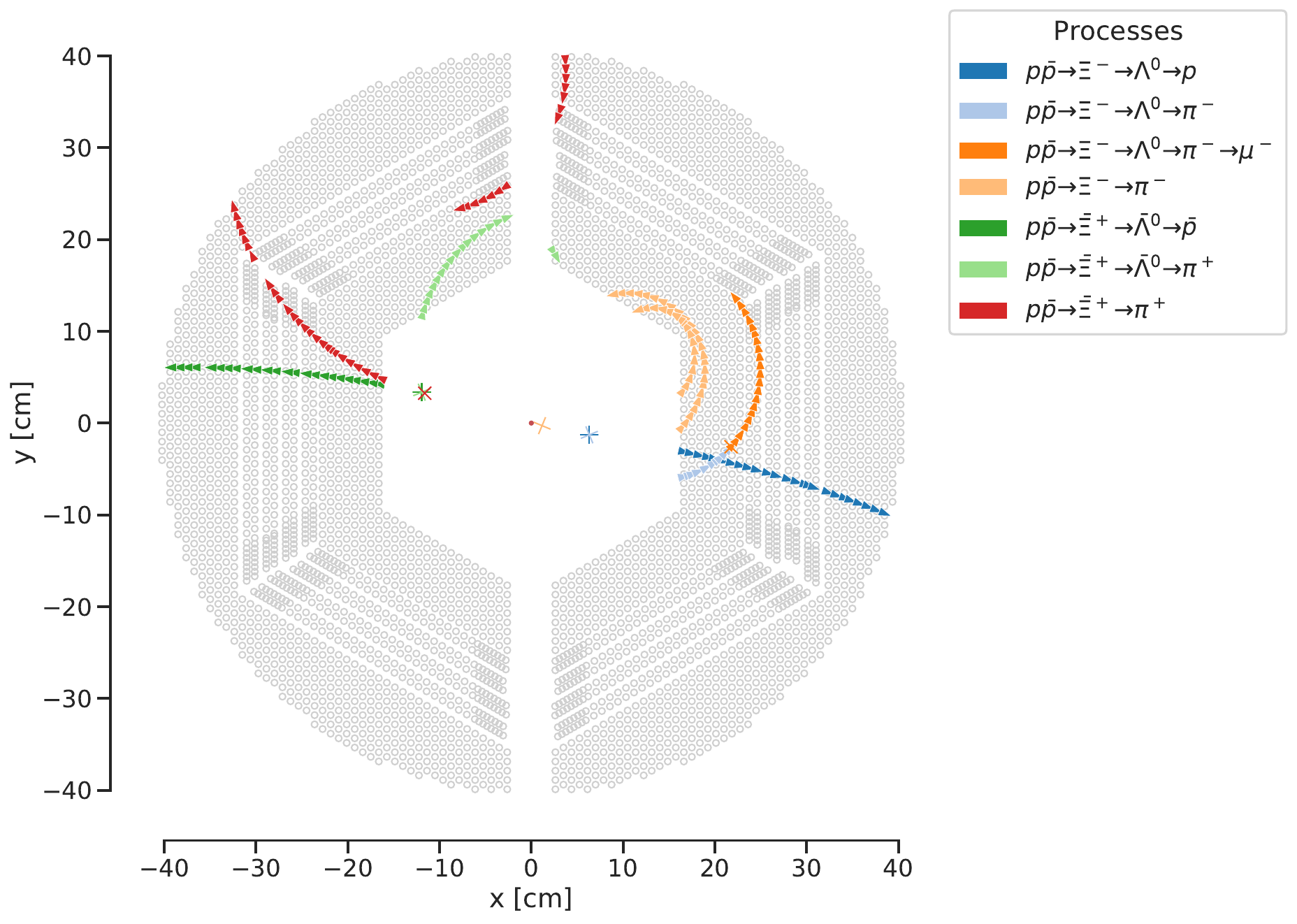}}
  \qquad
  \subfloat[]{\includegraphics[width=0.4\linewidth]{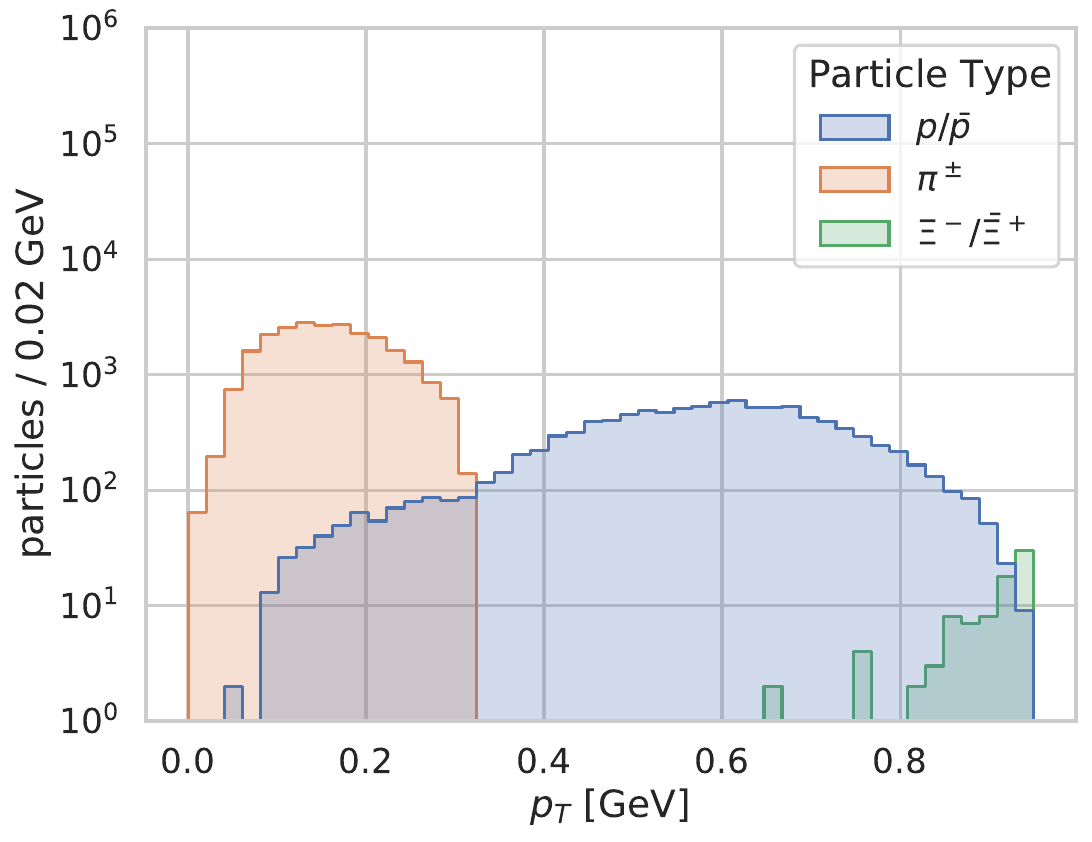}}
  \caption{(a) $xy$-projection of the particle production vertices (crosses) and STT tube entry points (arrow heads) for a hyperon event, with the momentum directions of the incident particle being indicated by the direction of the arrow heads. Particles are represented by different colors, and the legend shows the complete sequence of their mother particles. (b) $p_T$ distribution of particles creating hits in the STT, which correspond to the primary hyperon decay chain.}
  \label{fig:sim}
\end{figure}

For this work, MC samples of muons and hyperons containing $10^5$ events each were generated. Analogous to Ref. \cite{Akram.2025}, each event in the muon sample contains five $\mu^+\mu^-$ pairs, where the muons are isotropically distributed within the STT acceptance around the IP with momenta between \qtyrange{0.1}{1.5}{GeV/c}. For the hyperon sample, the production process $p\bar{p}\to\Xi^-\bar{\Xi}^+$ was simulated using EvtGen \cite{Ryd.52005} for an anti-proton beam with a momentum of \qty{4.6}{GeV} hitting a stationary proton target. The subsequent decays of $\Xi^-\to\Lambda\pi^-$ and $\Lambda\to p \pi^-$ as well as their complex conjugates, were simulated using GEANT4 \cite{Agostinelli.2003}. This simulation included the lifetimes of each particle and their interactions with the detector material and magnetic field. \Cref{fig:sim} (a) shows the particle trajectories in the STT of a selected hyperon event. Furthermore, \cref{fig:sim} (b) shows the transverse momentum $p_T$ distribution of particles detected by the STT, which correspond to the primary hyperon decay chain. The simulations do not consider pile-ups, leading to an average multiplicity of 9.8 and 3.4 particles causing hits in the STT per event for the muon and hyperon samples, respectively. For the following track reconstruction, particles produced in secondary processes, such as bremsstrahlung and pion decays, were omitted. Hits in the skewed layers were excluded because three-dimensional hit positions cannot be extracted directly from the tubes. Instead, they must be reconstructed, which introduces ambiguities and positional uncertainties that considerably increase the complexity of the tracking problem  \cite{IkegamiAndersson.2021}. Therefore, only the polar coordinates $\rho$ and $\phi$ of the straight tube centers, as well as the isochrone radii $r$, of each hit, were used for the following track reconstruction.

\section{Track Reconstruction}
\label{main_section}
The IGNN-based track reconstruction pipeline used in this work, was originally developed by the Exa.TrkX group \cite{Ju.2021} for the TrackML challenge \cite{Amrouche.2020,Amrouche.2023} and then later adopted for the PANDA experiment in Ref. \cite{Akram.2025}. In the following subsections, each step of the pipeline will be introduced and their performance will be evaluated and discussed.

\subsection{Graph Construction}
\label{graph_const}
The objective of a track reconstruction pipeline is to determine which hits were produced by the same particle, utilizing the provided detector information. For this purpose, graphs are an established method for representing hits and their relationships in a non-Euclidean detector system. In a graph, each hit corresponds to a node, and the connections between these nodes are called edges. In the graph construction stage, nodes are assigned the detector information from their corresponding hits ($\rho,\phi,r$), and edges are created to represent the possibility that two nodes are related. In the chosen heuristic edge construction method, nodes in the same or adjacent STT layers are connected, provided that they are in the same or an adjacent sector. The graphs that are created from these nodes and edges are called input graphs. To evaluate the graph construction and label graphs for subsequent IGNN training, MC truth information was used to create truth graphs that contain only the true edges corresponding to the true particle trajectories. Using the truth graphs, the edges of the input graph were labeled as either true or false. An edge is labeled as true if it exists in both graphs and as false if it only exists in the input graph. Edges that only exist in the truth graph are called "missing edges". Using this method, 99.45\% of true hyperon edges are retained, while 18.41\% of constructed edges are labeled true. True edges are lost, when tracks skip layers, or if they leave the STT volume in one layer and reenter it in another. In the next section, it is explained how an IGNN was used to distinguish between true and false edges.

\subsection{Edge Classification}
\label{classification}
\begin{figure}[!htb]
  \centering
  \subfloat[]{\includegraphics[width=0.4\linewidth]{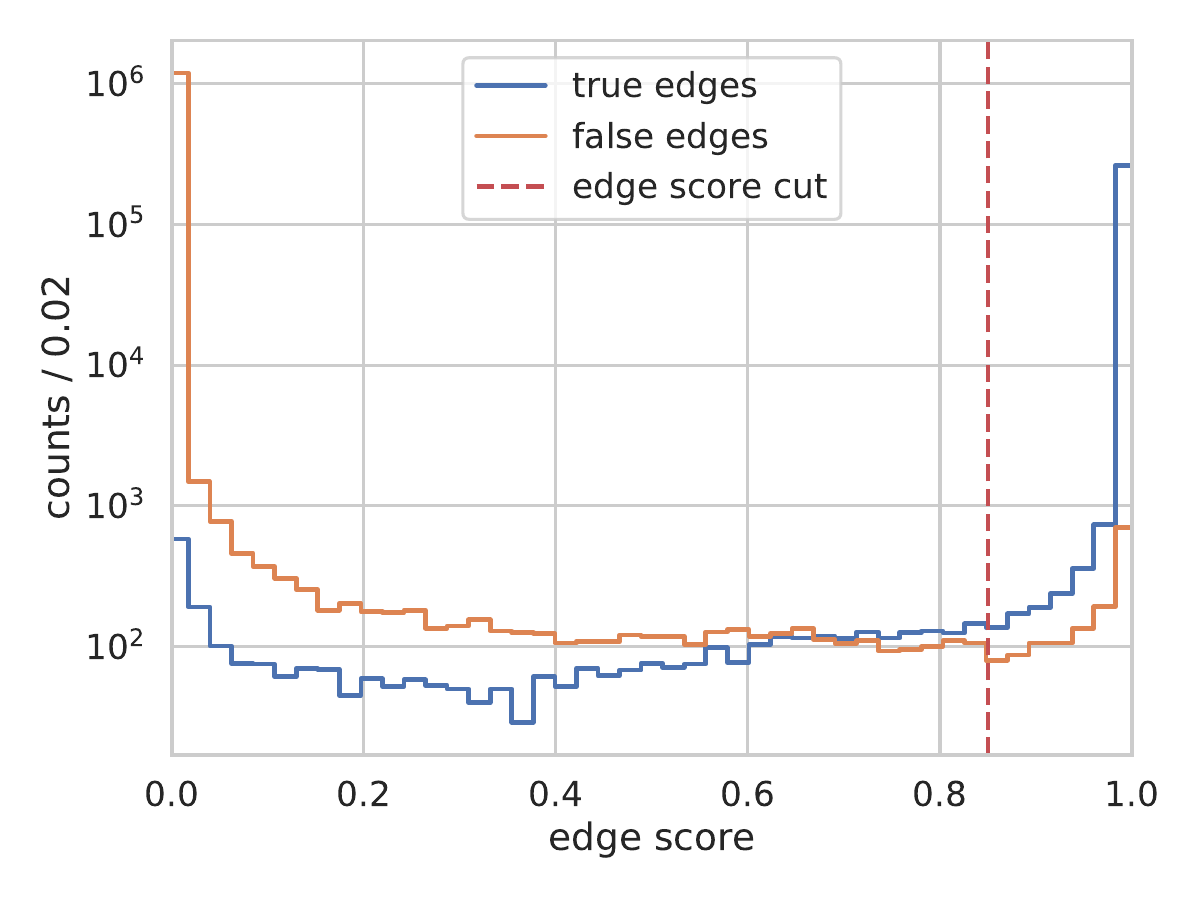}}
  \qquad
  \subfloat[]{\includegraphics[width=0.4\linewidth]{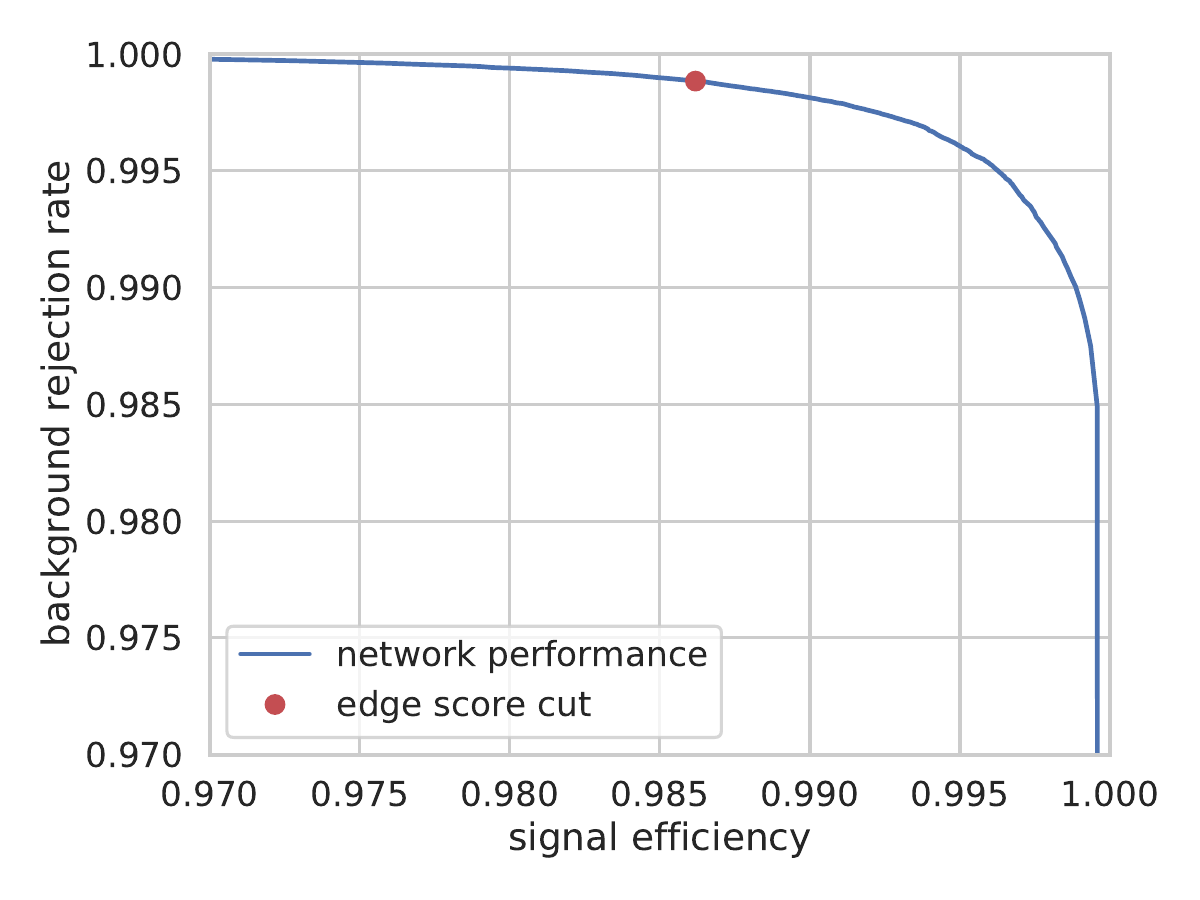}}
  \caption{(a) Edge score distributions of true edges (blue) and false edges (orange) from the hyperon test sample using the IGNN trained on both the muon and hyperon data. The chosen minimal edge score of 0.85 is shown as a red dashed line. (b) Background rejection rate plotted against the signal efficiency. The network performance for different minimal edge scores is shown in blue, and the performance at the edge score cut is shown as a red dot.}
  \label{fig:classification}
\end{figure}

At this step, each event corresponds to a labeled input graph. Then, an IGNN was trained to assign a score between 0 and 1 to each edge of the graphs. A higher score indicates greater certainty from the network that the edge is a true edge. \Cref{fig:classification} depicts a schematic representation of the IGNN, while a detailed description of the network architecture can be found in Ref. \cite{Choma.01072020}. For the network, the same hyperparameter as in Ref. \cite{Ju.2021} were used.

\begin{figure}[!htb]
  \centering
  \includegraphics[width=0.7\linewidth]{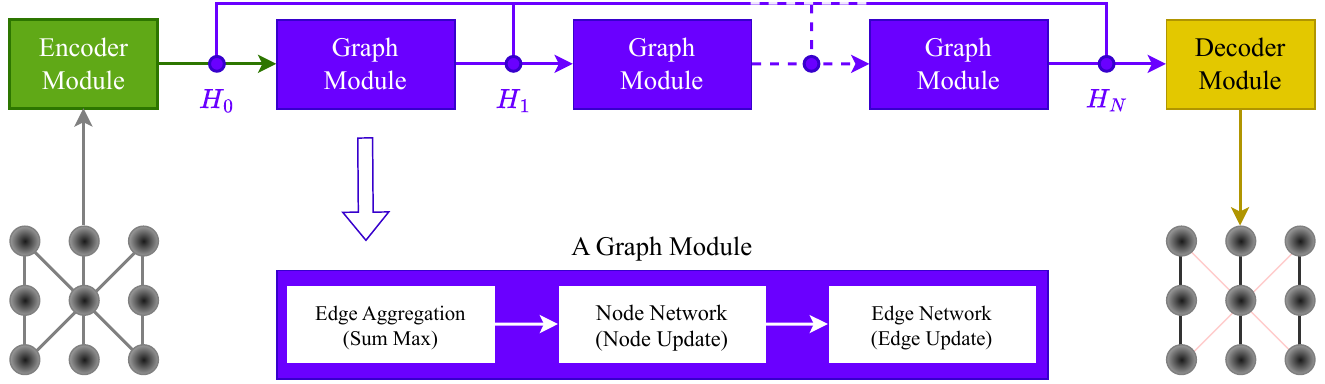}
  \caption{Schematic representation of the IGNN used in this work. It shows how a graph is passed trough a encoder module, several graph modules, representing the message passing step, and then a decoder module. The resulting edge scores are indicated by a red line for a low score and a black line for a high score. Figure taken from Ref. \cite{Akram.2025}.}
  \label{fig:ignn}
\end{figure}

\noindent The simulation samples were subdivided into 90\% training events, 5\% validation events, and another 5\% testing events for subsequent network and pipeline performance evaluation. Using the training and validation events, the IGNN was trained a total of three times using the same training parameters shown in Ref. \cite{Akram.2025}. First, the network was trained without any prior training using the muon and hyperon samples, respectively. The validation loss minimum was reached after 40 epochs of training with the muon sample and after 72 epochs with the hyperon sample. Then, the training was repeated with the hyperon sample, this time starting from the pre-trained state reached after the muon training. During this training, the validation loss minimum was already reached after 51 epochs. The fact that this training took less time than the training using only the hyperon sample indicates that the network learned more general patterns from the muon sample that could be transferred to the pion and (anti-)proton tracks of the hyperon data. Additionally, the network generally benefits from more training data, especially if it contains new signatures, such as secondary vertices, that it has not encountered before. The edge score distribution inferred from the network trained with the muon and hyperon sample for the hyperon test sample is shown in \cref{fig:classification} (a). Furthermore, the rejection rate of false edges (background rejection rate) against the retention rate of true edges (signal efficiency) is shown for different minimal edge score values in \cref{fig:classification} (b). An optimal minimal edge score of 0.85 was determined, removing all edges with a score below this value. This edge score cut leads to background rejection rate of over 99.9\% while retaining a signal efficiency of 98.9\%. The resulting test samples and their corresponding edge scores were then used in the graph segmentation step, which will be discussed in the next section.

\subsection{Graph Segmentation}
\label{segmentation}
In the final step of the pipeline, track candidates were formed by clustering the nodes together using the remaining edges after the edge score cut. To accomplish this, the DBSCAN (Density-Based Spatial Clustering of Applications with Noise) \cite{Ester.1996} algorithm was used. To evaluate the track reconstruction performance, the MC truth information was compared to the track candidates resulting from the pipeline. A two-way matching scheme was used, where a track candidate was matched with a particle if more than 50\% of its hits corresponded to that particle, and a particle was matched with a track if more than 50\% of its hits were within that track. The total tracking efficiency is given as $\epsilon_\text{tot} = N^\text{(particle)}_\text{matched}/N^\text{(particle)}$, with $N^\text{(partilce)}$ being the number of particles that left hits in the STT and $N^\text{(partilce)}$ and $N^\text{(particle)}_\text{matched}$ being the number of these particles matched to at least one track. Since this metric depends heavily on detector acceptance, an additional efficiency metric called algorithm efficiency was introduced. This metric only considers particles that left at least six hits in the STT and is defined as $\epsilon_\text{alg} = N^\text{(trackable particle)}_\text{matched}/N^\text{(trackable particle)}$. Additionally, the clone rate, the rate at which a particle was matched to more than one track, and the ghost rate, the rate at which no particle was matched to a track, were used for evaluation. The performance of the pipeline, evaluated on hyperon events, for the three differently trained IGNNs can be seen in \cref{tab:performance}. In this comparison, the IGNN trained on the hyperons performed worse than the one trained on muons, while the IGNN trained on both samples performed the best in all metrics. The good performance of the pipeline with a network trained on muons verifies that the IGNN generalizes well between different particle types. That the performance after the hyperon training was comparatively worse can be explained by the fact that there were fewer tracks in the hyperon sample to train on. This may also explain why the training with both samples performed the best. To confirm this assumption, in a future study, the IGNN should be trained with more data for all three scenarios. This should enable the separation between the effects of the increased training data and the difference in complexity between the two samples. Compared to the $p\bar{p}\to\Lambda\bar{\Lambda}$ sample studied in Ref. \cite{Akram.2025}, the efficiencies reached in this work were slightly lower, while the clone rate almost doubled and the ghost rate remained within the given uncertainties. The increased clone rate can be explained by the higher particle multiplicity per event, leading to an increased occurrence of overlapping tracks. Edge scores at crossing points tended to be lower, increasing the risk of breaking the tracks and thereby raising the clone rate. This hypothesis is supported by the higher clone rate observed in Ref. \cite{Akram.2025} for the evaluation with the high multiplicity muon sample.

\begin{table}[!htb]
  \begin{center}
    \caption{Total tracking efficiency $\epsilon_\text{tot}$, algorithms efficiency $\epsilon_\text{alg}$, clone rate, and ghost rate of the tracking pipeline for the three differently trained IGNNs.}
    \label{tab:performance}
    \begin{tabular}{l|cccc}
      \hline
      \hline
      IGNN Training Sample(s) & $\epsilon_\text{tot}$ [\%] & $\epsilon_\text{alg}$ [\%] & Clone Rate [\%] & Ghost Rate [\%] \\
      \hline
      Muon &  87.5  & 94.9 & 15.4 & 0.3 \\
      Hyperon & 86.0 & 93.2 & 19.6 & 0.6 \\
      Muon \& Hyperon & 89.1 & 96.6 & 11.9 & 0.1 \\
      \hline
      \hline
    \end{tabular}
  \end{center}
\end{table}

\begin{figure}[!htb]
  \centering
  \subfloat[]{\includegraphics[width=0.4\linewidth]{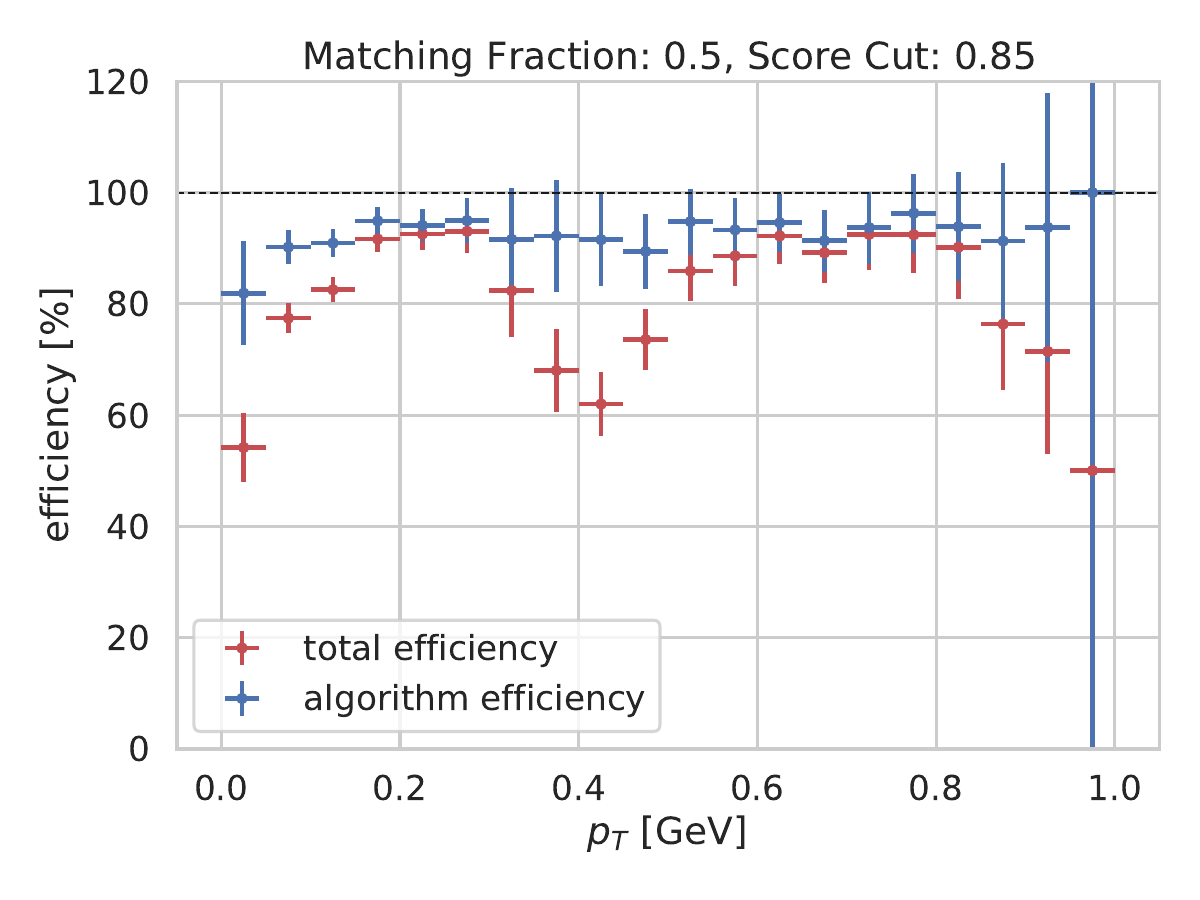}}
  \qquad
  \subfloat[]{\includegraphics[width=0.4\linewidth]{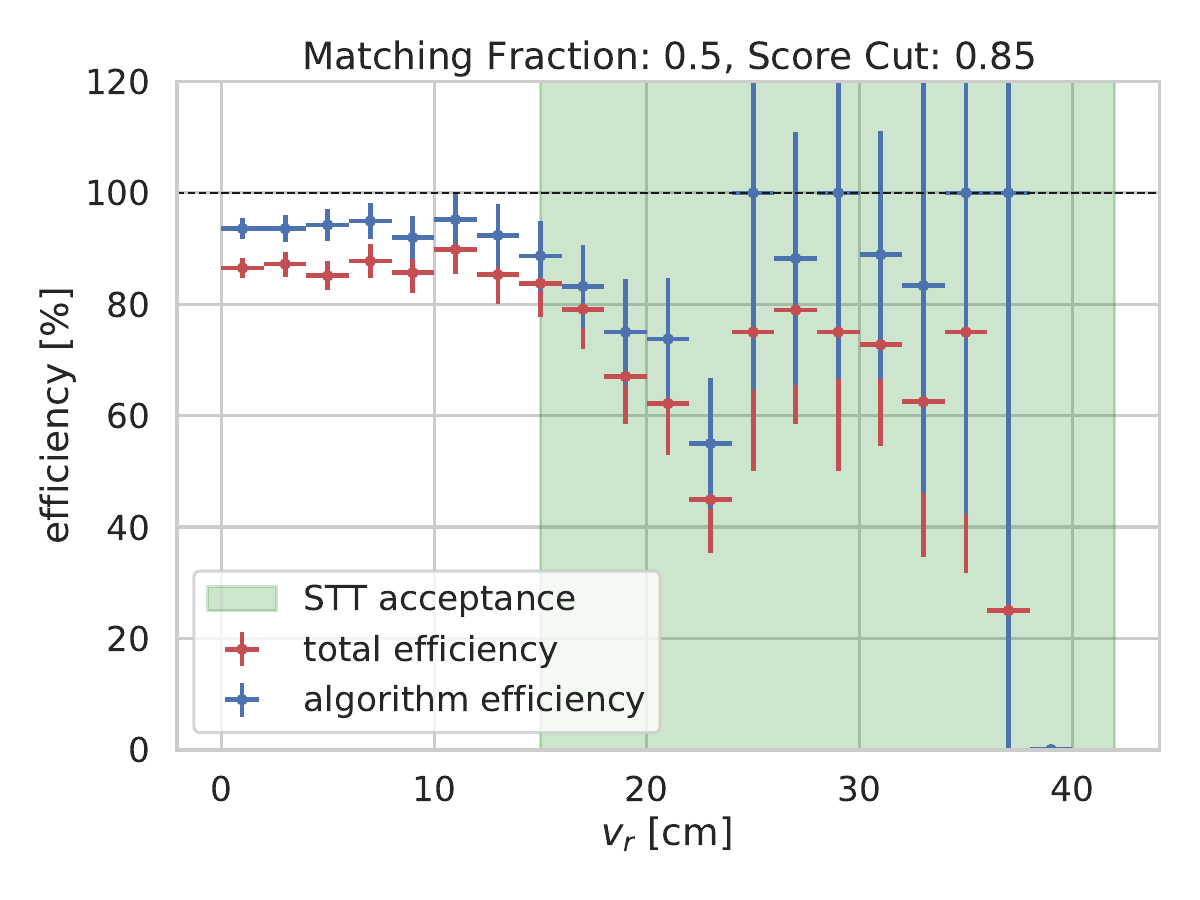}}
  \caption{Distributions of the total and algorithm efficiencies, depending on $p_T$ (a) and $v_r$ (b). The uncertainties are calculated under the assumption that the number of matched particles follows a Poisson distribution.}
  \label{fig:seg}
\end{figure}

\noindent For the IGNN trained on both samples, the tracking efficiencies in dependence on the reconstructed particles' $p_T$ and the radial distance of their production vertices from the IP $v_r$ can be seen in \cref{fig:seg}. Apart from a slight dip at $p_T<\qty{25}{MeV}$, the algorithm efficiency stayed constant over the whole momentum region, while the total efficiency showed dips related to the detector acceptance. Furthermore, there was a decrease in the efficiencies visible for production vertices within the STT volume, while vertices outside the STT had no observable effect on the efficiencies. This demonstrates that the algorithm is generally robust against secondary vertices, but struggles with tracks starting within the detector. Further tests need to be performed to deduce if this results from an insufficient amount of training data or from the employed methods.

\section{Conclusion}
\label{conclusion}
The presented tracking pipeline was successfully tested for the reconstruction of $p\bar{p}\to\Xi^-\bar{\Xi}^+$ events. It was shown that using an IGNN trained only on muon events still achieves an algorithm efficiency of over 94\%, which demonstrates the generalization capabilities of the network. Furthermore, an algorithm efficiency of over 96\%, and a decreased clone and ghost rate were reached performing additional training using hyperon events. It was also shown, that the algorithm efficiency is only slightly reduced for low $p_T$, and that tracks below \qty{25}{MeV\per c} could be reconstructed. Additionally, it was observed, that radially displaced production vertices only decrease the efficiency when they occur within the STT volume. Therefore, this work further demonstrates the merits of using the presented IGNN-based tracking pipeline for hyperon reconstruction in low- to medium energy hadron experiments, such as PANDA, while promoting further studies of these methods. Such studies should continue to investigate the effects of the size and complexity of the training data. Moreover, information from other PANDA tracking systems and skewed straw tubes, as well as hits from electronic noise and secondary processes, should be included in the future. 

\Acknowledgements
This work has received founding by the Ministry for Culture and Science of the State North Rhine-Westphalia under funding code NW21-024-E. The authors are grateful to the Knut and Alice Wallenberg Foundation (2021.0299 and 2023.0315) (Sweden) and the Swedish Foundation for International Cooperation in Research and Higher Education (CH2018-7756). Travel support was provided by the Institute for Research and Innovation in Software for High Energy Physics (IRIS-HEP).


\printbibliography


\end{document}

%% file: econfmacros.tex
\def\beq{\begin{equation}}
\def\eeq#1{\label{#1}\end{equation}}
\def\eeqn{\end{equation}}

\def\beqa{\begin{eqnarray}}
\def\eeqa#1{\label{#1}\end{eqnarray}}
\def\eeqan{\end{eqnarray}}

\let\bar=\overbar

\def\Dslash{\not{\hbox{\kern-4pt $D$}}}
\def\dslash{\not{\hbox{\kern-2pt $\del$}}}

\def\msb{{\bar{\ssstyle M \kern -1pt S}}}

